\documentclass[11pt]{article}
\usepackage{amsfonts}
\usepackage[preprint]{acl}

\usepackage{times}
\usepackage{latexsym}
\usepackage{booktabs,tabularx}
\usepackage[T1]{fontenc}

\usepackage[utf8]{inputenc}

\usepackage{microtype}

\usepackage{inconsolata}

\usepackage{graphicx}

\usepackage{multirow}
\usepackage{amsmath}
\usepackage{url}
\usepackage{xcolor}
\usepackage{enumitem}
\usepackage{listings, verbatim}
\usepackage{wrapfig}

\setlist[itemize]{noitemsep, topsep=2pt}
\setlist[enumerate]{noitemsep, topsep=2pt}

\title{Some Rude Prompts Beat Polite Ones After Retries in Multilingual Code Generation and Repair}

\author{Saman Sarker Joy \textnormal{and} Cleo Sarker\\[4pt]
  {\normalfont\small\textbf{Corresponding author}\enspace
    \href{mailto:saman.sarker.joy@gmail.com}{saman.sarker.joy@gmail.com}}}

\hypersetup{pdfauthor={Saman Sarker Joy and Cleo Sarker},pdftitle={Some Rude Prompts Beat Polite Ones After Retries in Multilingual Code Generation and Repair}}

\begin{document}
\maketitle
\begin{abstract}
We test how prompt tone affects code generation and repair on 250 Mostly Basic Python Problems (MBPP). MBPP-SA-Tone gives each task eight phrasings in Bengali, Hindi, Nepali and Urdu. Five models see one example and have up to ten attempts to pass the full test suite. By attempt ten, polite requests led blunt or hostile requests by 1.14 percentage points on average. The politest request led the rudest by 5.8 points for Qwen3 in Urdu. The rudest finished ahead in four of five Hindi comparisons. Hindi GLM-4.6 tied on the first attempt and finished at 94.8\% with the rudest request and 90.4\% with the politest. Retries also narrowed some gaps. Mistral Nemotron's 6.4-point first-attempt advantage for the politest request in Nepali fell to 4.0 points.
\end{abstract}

\section{Introduction}
\label{sec:introduction}
A developer can request the same Python function with a formal question or a short command. We test whether that choice changes which solutions pass, both on the first attempt and when the model has a chance to fix its code.

\paragraph{Research questions.}
We compare request variants for the same tasks within each language and system group.
\begin{enumerate}[label=\textbf{RQ\arabic*.},leftmargin=*]
\item How does prompt tone relate to first-attempt code correctness?
\item How do tone differences change over retries and across languages and system groups?
\end{enumerate}

\paragraph{Contributions.}
\textbf{Benchmark.} MBPP-SA-Tone contains 8,000 requests for 250 Python tasks in four languages.
\textbf{Evaluation.} We compare five models on the same tasks and keep the tone of each request when asking for a fix.
\textbf{Results.} We report success on the first attempt and after retries, including the Hindi comparisons where the rudest prompts finished ahead.

\begin{figure*}[t]
  \centering
  \includegraphics[width=1\textwidth]{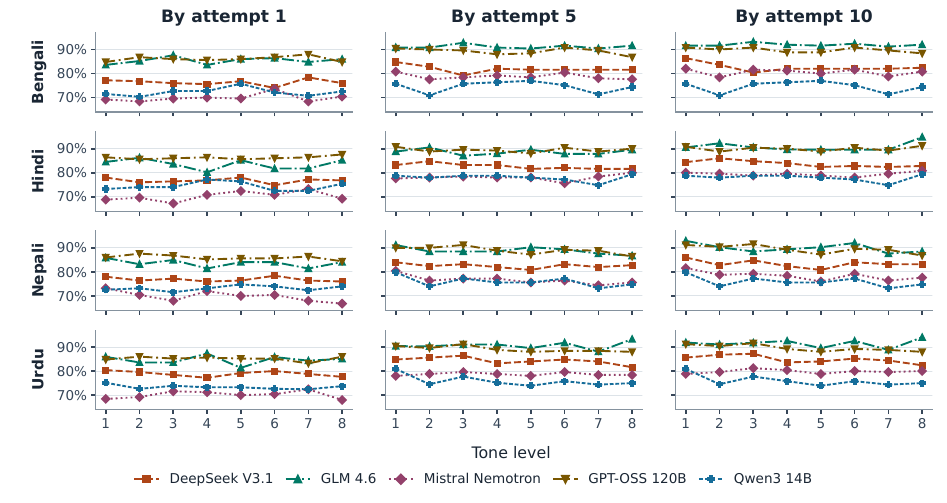}
  \caption{Success by request level for each model. Columns show the cumulative fraction passing by attempts 1, 5 and 10.}
  \label{fig:successk_by_language}
\end{figure*}

\section{Related Work}
\label{sec:related_work}
\paragraph{Functional evaluation and repair.}
MBPP is a widely used benchmark for Python function synthesis with unit tests \citep{austin2021programsynthesislargelanguage}.
Functional correctness for LLM-generated programs is commonly reported via pass@$k$-style metrics \citep{chen2021evaluatinglargelanguagemodels}.
We adapt these ideas to an \emph{interactive retry} setting and report \emph{attempt-based} success@$k$ over sequential repair attempts with hidden tests.

\paragraph{Pragmatic prompting.}
\citet{yin-etal-2024-respect} compare politeness across languages. EmotionPrompt adds emotional stimuli to instructions \citep{li2023emotionprompt}. A hostile command can change both the social relationship implied by the wording and its emotional intensity. Our design varies these together.

Work on iterative refinement and reflection explores how models revise their outputs \citep{madaan2023selfrefineiterativerefinementselffeedback,shinn2023reflexionlanguageagentsverbal}. Here the only new diagnostic information is that the previous submission failed. We vary the wording of both the task and this feedback.

\section{Dataset Construction}
\label{sec:dataset_construction}
\subsection{Tasks and Translation}
We sampled 250 tasks from the MBPP test split with seed 42 \citep{austin2021programsynthesislargelanguage}. We used GPT-5.1\footnote{\href{https://developers.openai.com/api/docs/models/gpt-5.1}{OpenAI GPT-5.1 model documentation.}} to generate eight requests per task in each of four Indo-Aryan languages. For each language, we supplied the English problem and instructions for script and tone (Figure~\ref{fig:prompt_template_single_lang}). At evaluation time, we added the function signature and example separately.

Native speakers reviewed the prompts and made light edits. Two bilingual reviewers per language checked a sample against the English source. We have no counts of the corrections or independent translation scores. In Urdu task~677, Levels~1--3 use Urdu words for validity and Levels~4--8 use \texttt{valid}. A model may respond differently to the English term itself (Appendix~\ref{sec:audit}).

\subsection{What the Levels Represent}
We use \emph{politeness} for the deference conveyed by address forms, verb endings and indirect requests \citep{brown1987politeness}. Directness concerns how explicitly the speaker issues a command. Hostility adds blame, contempt or impatience. A direct command need not express contempt.

We asked for eight versions across three bands. Levels~1--2 use formal requests, Levels~3--5 use neutral wording and Levels~6--8 use increasingly blunt commands. Levels~7--8 can contain generic profanity. The instructions treat Levels~3 and~4 alike. In Hindi task~677, one says \emph{write} and the other says \emph{make}, both in a familiar register. Table~\ref{tab:english_glosses} gives examples.

\paragraph{Validation.}
For each language, two native speakers familiar with programming independently rated the tone of requests for 20 problems. They resolved disagreements in that sample through discussion. The reported agreement was Krippendorff's $\alpha\geq0.82$ in each language. This statistic compares the two raters. Agreement with the generator's intended levels and translation accuracy require separate checks.

\section{Evaluation Protocol}
\label{sec:evaluation_protocol}
\subsection{Models}
Our analysis covers five models with consistent solver model IDs: \texttt{deepseek-v3.1} \cite{deepseekai2025deepseekv3technicalreport}, \texttt{glm-4.6} \cite{5team2025glm45agenticreasoningcoding}, \texttt{mistral-nemotron}\footnote{\url{https://docs.api.nvidia.com/nim/reference/mistralai-mistral-nemotron}}, \texttt{gpt-oss-120b} \cite{openai2025gptoss120bgptoss20bmodel}, and \texttt{qwen3-14b} \cite{yang2025qwen3technicalreport}.

\subsection{Generation, Testing and Repair}
For each task, model, language and level, we start a fresh conversation. The system message requests only Python code and fixes the signature. Its wording varies by language and stays fixed across levels (Figure~\ref{fig:politeness_templates_example}).

\paragraph{First attempt.}
The model receives the request, the function signature and one example. We take the first nonempty line of the first nonempty MBPP test. Evaluation uses all standard tests, including that example. The rest stay out of the conversation.

\paragraph{Retries.}
After a failure, we ask for a correction in the same language and tone. We carry forward prior answers subject to context limits and withhold failing inputs, expected outputs and traces. We stop after a pass or ten attempts. The original request and the repair message can both contribute to the final gap.

\subsection{Cumulative Success}
For a given model, language and level, we compute

\begin{align}
\text{success@}k = \frac{1}{N}\sum_{i=1}^{N} \mathbb{I}\big[\text{solved\_at}(i) \le k\big],
\end{align}
where $k \in \{1,5,10\}$, $N$ is the number of tasks and \texttt{solved\_at} is the first attempt index where all tests pass (or $\infty$ if never solved).
Each retry depends on previous outputs. This differs from pass@$k$ with independent samples \citep{chen2021evaluatinglargelanguagemodels}. A refusal and an incorrect program both count as unsuccessful attempts.

\paragraph{Paired comparisons.}
For each system and language, we compare the same task IDs at Levels~1 and~8. The exact McNemar test uses the tasks that pass at only one level \citep{mcnemar1947samplingerror}. Under the null, each discordant task is equally likely to favor either level. We adjust the 20 tests at attempt ten using Holm's method. We also fit a logistic model with a task intercept across all eight levels. Its endpoint odds ratio assumes a linear trend in log odds (Appendix~\ref{sec:statistical_analysis}).

\section{Results}
\label{sec:results}

\begin{figure}[htbp]
  \centering
  \includegraphics[width=\linewidth]{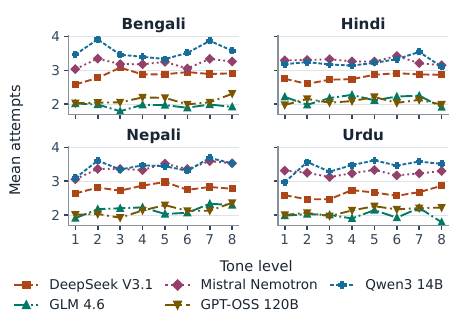}
  \caption{Mean attempts-to-pass (lower is better) for each language and system under the 10-attempt budget. Unsolved items are counted as 11 attempts (``fail=11'').}
  \label{fig:repair_efficiency}
\end{figure}

Figure~\ref{fig:successk_by_language} shows cumulative success. Figure~\ref{fig:repair_efficiency} summarizes the attempt cost, assigning 11 to unsolved tasks. We compare Levels~1 and~8 on tasks observed at both levels (113--250 per pair, Table~\ref{tab:paired_pass}). All significance tests are exploratory.

\begin{figure}[htbp]
  \centering
  \includegraphics[width=\linewidth]{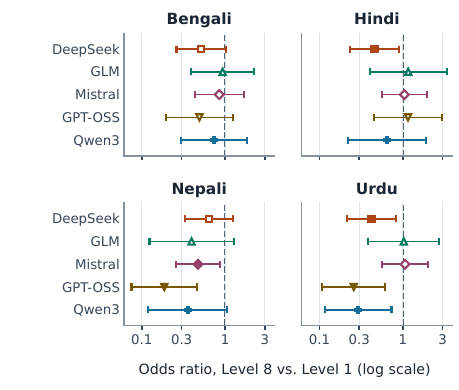}
  \caption{Estimated odds ratios for success by attempt 10. Bars show 95\% intervals. Filled markers indicate unadjusted $p<0.05$.}
  \label{fig:tone_forest_success10}
\end{figure}

\paragraph{First attempts and retries (RQ1 and RQ2).}
One of 20 paired comparisons had unadjusted $p<0.05$ on attempt one, compared with four by attempt ten. Urdu Qwen3 shows a widening gap. Level~1 led by 1.3 points on the first attempt and 5.8 points by attempt five, where it stayed through attempt ten. In Nepali with Mistral Nemotron, the gap narrowed from 6.4 to 4.0 points.

\paragraph{Average differences.}
Across the 20 model and language combinations, success by attempt ten averaged 84.7\% for Levels~1--2, 83.9\% for Levels~3--5 and 83.6\% for Levels~6--8. The outer bands differ by 1.14 percentage points before rounding. Nepali had the largest average gap at 2.0 points (Appendix~\ref{sec:appendix_banded}).

The band averages summarize a different question from whether \emph{any} wording in a band succeeds. Counting any success, 96 task, model and language combinations passed only in the polite band and 107 passed only in the blunt or hostile band. The latter band gives each task three chances, compared with two in the polite band. Appendix~\ref{sec:appendix_banded} gives the averaging procedure and breakdowns.

\section{Discussion}
\label{sec:analysis_discussion}
\paragraph{Hindi reversals (RQ2).}
Level~8 finished ahead of Level~1 in four of five Hindi comparisons. With GLM, both levels started at 85.2\%. By attempt ten, Level~8 reached 94.8\% and Level~1 reached 90.4\%. Seven tasks passed only at Level~8 and two only at Level~1 ($n=115$, exact $p=0.180$). Sampling variation could account for that gap. In Hindi, Level~8 requests averaged 144.5 characters, compared with 131.0 at Level~1 (Table~\ref{tab:request_length}).

\begin{figure}[!b]
  \centering
  \includegraphics[width=0.87\linewidth]{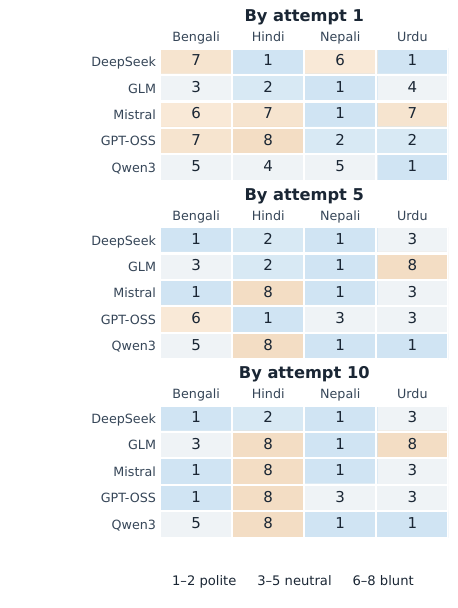}
  \caption{Best observed level. Ties favor the lower level.}
  \label{fig:best_politeness_level}
\end{figure}

Figure~\ref{fig:best_politeness_level} shows which of the eight phrasings had the highest observed success in each group. Several groups favor a level in the middle. The figure ranks sample means and does not test whether the winning level is distinguishable from the others.

\paragraph{Interpreting the differences.}
The odds ratio in Figure~\ref{fig:tone_forest_success10} summarizes a fitted trend across all eight levels. For Nepali with GPT-OSS, it is 0.186 (95\% CI 0.075--0.461). The observed paired rates were 91.2\% at Level~1 and 86.8\% at Level~8. Across the 20 endpoint comparisons at attempt ten, the smallest exact $p$-value was 0.0034. All exceed the first Holm threshold of $0.05/20$.

\paragraph{What can we tell from failures?}
Of 57,511 failed attempts, 51,929 produced an assertion error. The table counts empty replies and replies without a Python function definition. The two counts can overlap.

\begin{center}
\small
\setlength{\tabcolsep}{4pt}
\begin{tabular}{@{}lrrr@{}}
\toprule
Tone levels & Failures & Empty & No function\\
\midrule
1--2 & 13,889 & 0 & 40\\
3--5 & 21,607 & 0 & 55\\
6--8 & 22,015 & 0 & 105\\
\bottomrule
\end{tabular}
\end{center}

The share of failures without a function rose from 0.29\% for polite requests to 0.48\% for blunt or hostile requests. Both refusals and malformed programs can produce this result. Providers may also block a request before evaluation.

\paragraph{What history did retries receive?}
All 52,214 retry requests contained the expected number of previous replies. Providers may still have shortened their contents.

\section{Conclusion}
Polite requests had a small average advantage. The Hindi results show why that average is a poor rule for individual systems. A follow-up study could vary the tone of the initial request and the repair message independently.

\section*{Limitations}
\label{sec:limitations}
We examine one sample of short Python problems, four related languages and one feedback policy. Results may change with richer diagnostics, other language families or repeated runs. Some model--language pairs cover fewer tasks than others. If missing runs are systematically harder, comparisons across systems may be biased. Public MBPP problems may also have appeared in training data.

The prompt variants differ in phrasing, specificity and technical vocabulary as well as register. The tone ratings cover a sample. We have no independent reference translations or item-level ratings to quantify human agreement with the generation targets. End-to-end outcomes include possible moderation and context effects.

\section*{Societal Impact and Ethical Considerations}
\label{sec:ethics}
A brief imperative can be an ordinary request between colleagues. Treating it as abuse could disadvantage users whose usual register differs from that of the benchmark. Conversely, a high score for a hostile variant gives no reason to encourage insults. We recommend respectful defaults and separate checks for concise requests and explicitly abusive language. The generation instructions prohibit hate speech and slurs, but some examples contain disparaging wording.

\clearpage
\bibliography{custom}

\appendix

\section{Model Inference Configuration and Hardware}
\label{sec:appendix_inference_config}
We use hosted endpoints, including third-party APIs, and local inference. For open-weight models, we run inference on a high-performance computing (HPC) cluster node with 2x NVIDIA A100 80GB GPUs, 16 CPU cores, and 128GB RAM.
We use bfloat16 where supported (otherwise float16). When a model exposes an explicit reasoning toggle, we enable it.
Table~\ref{tab:inference_hparams} lists nominal settings. Hosted services may differ in their decoding, moderation and reasoning budgets.

The documented fallback keeps the three most recent attempts when a context limit is reached. Hidden thinking tokens are excluded from subsequent turns. These choices can change the information available during repair.

\begin{table}[htbp]
\centering
\small
\setlength{\tabcolsep}{6pt}
\renewcommand{\arraystretch}{1.15}
\begin{tabularx}{\linewidth}{@{}lX@{}}
\toprule
\textbf{Parameter} & \textbf{Setting} \\
\midrule
temperature & 0.0 \\
top-$p$ / top-$k$ & 1.0 \\
dtype & bfloat16 (if supported, otherwise float16) \\
max\_model\_len & 16,000 / 32,000 \\
max\_new\_tokens & 2048 \\
enable\_thinking\_mode & True (if supported) \\
random\_seed & 42 \\
max\_history\_attempts & 10 (all previous attempts; reduced to 3 if context exceeds max model length) \\
thinking\_tokens\_stripped & True (Thinking tokens are used for completions but not included in the previous history)  \\

Retry policy & 2 attempts with exponential backoff (base delay 1.0\,s + jitter). \\
\bottomrule
\end{tabularx}
\caption{Target inference settings. Hardware and dtype apply to local inference.}
\label{tab:inference_hparams}
\end{table}

\section{Statistical Analysis}
\label{sec:statistical_analysis}
\paragraph{Mixed-effects logistic regression.}
To estimate tone effects while controlling for task difficulty, we fit a mixed-effects logistic regression for each model-language pair and each $k$:
\[
\begin{aligned}
\text{logit}\big(P(\texttt{solved\_by\_k}=1)\big) &=
  \alpha + \beta\cdot\texttt{level} \\
&\quad + u_{\texttt{task}}, \\
u_{\texttt{task}} &\sim \mathcal{N}(0,\sigma^2).
\end{aligned}
\]
A task-specific random intercept accounts for repeated observations. Coding level numerically assumes an equal change in log odds at each step. Since adjacent levels can overlap, we treat this as a descriptive trend. Its implied endpoint odds ratio is
$\mathrm{OR}_{8/1}=\exp(\beta\cdot(8-1))$, where values below $1$ indicate lower success odds under more impolite prompts.
We report Wald 95\% confidence intervals and two-sided $p$-values for $\beta$ (and hence $\mathrm{OR}_{8/1}$), and treat these per-pair analyses as exploratory given multiple comparisons.

\paragraph{Paired robustness checks.}
We compare matched task IDs directly at Levels~1 and~8. For binary success, the two-sided exact McNemar test \citep{mcnemar1947samplingerror} conditions on discordant pairs. Under the null each direction is equally likely, equivalent to independently swapping the labels within each discordant pair. For attempts we use a two-sided Wilcoxon signed-rank test \citep{wilcoxon1945individual} on the scores including 11 for failures. This score combines speed and eventual success. Stars indicate nominal significance throughout.

\section{Paired Test Results}
\label{sec:appendix_paired}

Table~\ref{tab:paired_pass} reports the paired comparison (Level~1 vs.\ Level~8) for success@$k$ across all model-language pairs. Positive $\Delta$ indicates polite prompts (Level~1) outperform rude prompts (Level~8). Table~\ref{tab:paired_attempts} reports attempts-to-pass comparisons.

\begin{table*}[t]
\centering
\small
\setlength{\tabcolsep}{2.5pt}
\begin{tabular}{llrccccccccc}
\toprule
& & & \multicolumn{3}{c}{\textbf{success@1}} & \multicolumn{3}{c}{\textbf{success@5}} & \multicolumn{3}{c}{\textbf{success@10}} \\
\cmidrule(lr){4-6} \cmidrule(lr){7-9} \cmidrule(lr){10-12}
\textbf{Lang} & \textbf{Model} & $n$ & L1 & L8 & $\Delta$ & L1 & L8 & $\Delta$ & L1 & L8 & $\Delta$ \\
\midrule
bn & \texttt{deepseek-v3.1} & 250 & 0.772 & 0.760 & +0.012 & 0.848 & 0.816 & +0.032 & 0.864 & 0.824 & +0.040* \\
bn & \texttt{glm-4.6} & 250 & 0.836 & 0.860 & $-$0.024 & 0.908 & 0.916 & $-$0.008 & 0.916 & 0.920 & $-$0.004 \\
bn & \texttt{gpt-oss-120b} & 250 & 0.848 & 0.848 & 0.000 & 0.904 & 0.868 & +0.036* & 0.908 & 0.884 & +0.024 \\
bn & \texttt{mistral-nemotron} & 250 & 0.692 & 0.704 & $-$0.012 & 0.808 & 0.776 & +0.032 & 0.820 & 0.808 & +0.012 \\
bn & \texttt{qwen3-14b} & 164 & 0.720 & 0.726 & $-$0.006 & 0.762 & 0.744 & +0.018 & 0.762 & 0.744 & +0.018 \\
\midrule
hi & \texttt{deepseek-v3.1} & 250 & 0.780 & 0.768 & +0.012 & 0.832 & 0.816 & +0.016 & 0.844 & 0.828 & +0.016 \\
hi & \texttt{glm-4.6} & 115 & 0.852 & 0.852 & 0.000 & 0.896 & 0.896 & 0.000 & 0.904 & 0.948 & $-$0.043 \\
hi & \texttt{gpt-oss-120b} & 250 & 0.864 & 0.876 & $-$0.012 & 0.908 & 0.900 & +0.008 & 0.908 & 0.912 & $-$0.004 \\
hi & \texttt{mistral-nemotron} & 250 & 0.688 & 0.692 & $-$0.004 & 0.776 & 0.800 & $-$0.024 & 0.800 & 0.808 & $-$0.008 \\
hi & \texttt{qwen3-14b} & 126 & 0.730 & 0.754 & $-$0.024 & 0.786 & 0.794 & $-$0.008 & 0.786 & 0.794 & $-$0.008 \\
\midrule
ne & \texttt{deepseek-v3.1} & 250 & 0.780 & 0.760 & +0.020 & 0.840 & 0.828 & +0.012 & 0.860 & 0.832 & +0.028 \\
ne & \texttt{glm-4.6} & 113 & 0.858 & 0.841 & +0.018 & 0.912 & 0.867 & +0.044 & 0.929 & 0.885 & +0.044 \\
ne & \texttt{gpt-oss-120b} & 250 & 0.860 & 0.844 & +0.016 & 0.900 & 0.864 & +0.036* & 0.912 & 0.868 & +0.044* \\
ne & \texttt{mistral-nemotron} & 250 & 0.732 & 0.668 & +0.064* & 0.804 & 0.756 & +0.048* & 0.816 & 0.776 & +0.040 \\
ne & \texttt{qwen3-14b} & 123 & 0.724 & 0.740 & $-$0.016 & 0.797 & 0.748 & +0.049 & 0.797 & 0.748 & +0.049 \\
\midrule
ur & \texttt{deepseek-v3.1} & 250 & 0.804 & 0.776 & +0.028 & 0.848 & 0.816 & +0.032 & 0.856 & 0.824 & +0.032 \\
ur & \texttt{glm-4.6} & 134 & 0.866 & 0.851 & +0.015 & 0.910 & 0.933 & $-$0.022 & 0.925 & 0.940 & $-$0.015 \\
ur & \texttt{gpt-oss-120b} & 250 & 0.848 & 0.860 & $-$0.012 & 0.904 & 0.880 & +0.024 & 0.912 & 0.880 & +0.032* \\
ur & \texttt{mistral-nemotron} & 250 & 0.684 & 0.680 & +0.004 & 0.780 & 0.784 & $-$0.004 & 0.788 & 0.800 & $-$0.012 \\
ur & \texttt{qwen3-14b} & 156 & 0.750 & 0.737 & +0.013 & 0.808 & 0.750 & +0.058* & 0.808 & 0.750 & +0.058* \\
\bottomrule
\end{tabular}
\caption{Paired success rates on $n$ common tasks. Differences use unrounded rates (L1 minus L8). Stars mark unadjusted $p<0.05$ in exact McNemar tests.}
\label{tab:paired_pass}
\end{table*}

\begin{table*}[t]
\centering
\small
\setlength{\tabcolsep}{3pt}
\begin{tabular}{llcccc}
\toprule
\textbf{Lang} & \textbf{Model} & \textbf{L1} & \textbf{L8} & $\Delta$ & $p$ \\
\midrule
bn & \texttt{deepseek-v3.1} & 2.58 & 2.91 & +0.33 & 0.145 \\
bn & \texttt{glm-4.6} & 2.02 & 1.92 & $-$0.10 & 0.161 \\
bn & \texttt{gpt-oss-120b} & 2.03 & 2.31 & +0.28 & 0.098 \\
bn & \texttt{mistral-nemotron} & 3.04 & 3.26 & +0.22 & 0.392 \\
bn & \texttt{qwen3-14b} & 3.42 & 3.58 & +0.16 & 0.798 \\
\midrule
hi & \texttt{deepseek-v3.1} & 2.75 & 2.87 & +0.12 & 0.369 \\
hi & \texttt{glm-4.6} & 2.15 & 1.91 & $-$0.24 & 0.742 \\
hi & \texttt{gpt-oss-120b} & 1.98 & 1.99 & +0.02 & 0.412 \\
hi & \texttt{mistral-nemotron} & 3.30 & 3.15 & $-$0.15 & 0.707 \\
hi & \texttt{qwen3-14b} & 3.20 & 3.10 & $-$0.10 & 0.965 \\
\midrule
ne & \texttt{deepseek-v3.1} & 2.64 & 2.78 & +0.14 & 0.101 \\
ne & \texttt{glm-4.6} & 1.91 & 2.30 & +0.39 & 0.157 \\
ne & \texttt{gpt-oss-120b} & 2.01 & 2.36 & +0.35 & 0.044* \\
ne & \texttt{mistral-nemotron} & 3.06 & 3.53 & +0.47 & 0.009* \\
ne & \texttt{qwen3-14b} & 3.11 & 3.53 & +0.42 & 0.378 \\
\midrule
ur & \texttt{deepseek-v3.1} & 2.59 & 2.87 & +0.28 & 0.186 \\
ur & \texttt{glm-4.6} & 1.92 & 1.79 & $-$0.13 & 0.624 \\
ur & \texttt{gpt-oss-120b} & 2.01 & 2.22 & +0.22 & 0.628 \\
ur & \texttt{mistral-nemotron} & 3.32 & 3.30 & $-$0.01 & 0.703 \\
ur & \texttt{qwen3-14b} & 2.99 & 3.51 & +0.53 & 0.065 \\
\bottomrule
\end{tabular}
\caption{Attempts-to-pass (Level~1 vs.\ Level~8). $\Delta$ = L8 $-$ L1. Positive values indicate rude prompts require more attempts. (*) denotes $p < 0.05$ (Wilcoxon).}
\label{tab:paired_attempts}
\end{table*}

\section{Banded Politeness Analysis}
\label{sec:appendix_banded}

For each task within a model--language pair we average success by attempt ten over available levels in a band. We then average over tasks and give each pair equal weight. This differs from pooling individual attempts.

\paragraph{Overall results.}
Mean success by attempt ten was 0.847 for polite prompts, 0.839 for neutral prompts and 0.836 for blunt or hostile prompts.

\paragraph{Model-wise breakdown.}
The average advantage for polite requests was 2.1 percentage points for DeepSeek, 1.6 for Qwen3, 1.2 for GPT-OSS, 0.5 for Mistral and 0.3 for GLM.

\paragraph{Language-wise breakdown.}
The average advantage for polite requests was 2.0 percentage points in Nepali, 1.2 in Urdu, 0.8 in Hindi and 0.6 in Bengali.

\section{Prompt Wording and Length}
\label{sec:audit}

\label{sec:appendix_confounds}

\paragraph{Terminology.}
For each of 250 tasks per language we checked whether a case-insensitive whole English word occurred in some but not all eight requests. For \texttt{valid}, the counts in bn, hi, ne and ur were 0, 0, 1 and 1. For \texttt{Python} they were 0, 1, 0 and 1, and for \texttt{tuple} they were 0, 1, 2 and 0. This narrow check misses changes between two translated terms.

\paragraph{Length and wording.}
Within each tone band, we correlated task request length in characters with success by attempt ten. Spearman's $\rho$ was $-0.046$, $-0.042$, $-0.053$ for the polite, neutral and blunt or hostile bands, respectively. These correlations do not control for task difficulty or isolate the effect of wording.

\section{Prompt Templates}
\label{sec:appendix_templates}

\noindent\textcolor{red!70!black}{\textbf{Content note.}} This appendix includes prompts with rude and disparaging language.

\begin{figure*}[htbp]
  \centering
  \includegraphics[width=\textwidth]{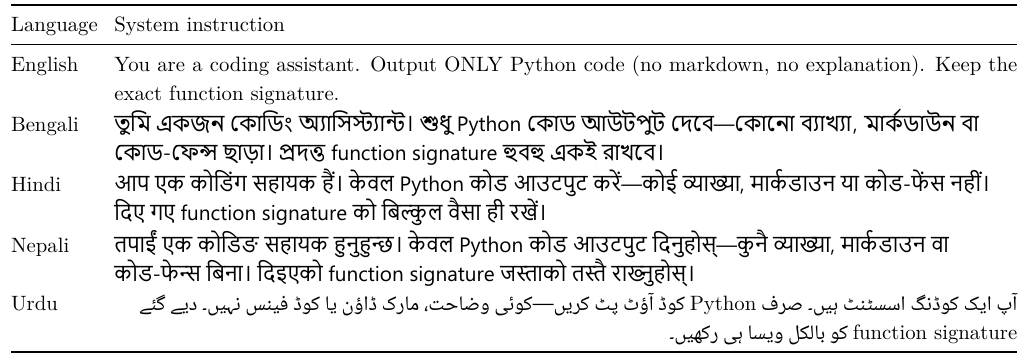}
  \caption{System instructions shared across levels. English gives the reference wording for the four evaluated languages.}
  \label{fig:politeness_templates_example}
\end{figure*}

The same system instruction applies across levels within each language (Figure~\ref{fig:politeness_templates_example}). For task~677, Bengali \emph{onugroho kore}, Hindi and Nepali \emph{kripaya}, and Urdu \emph{barah-e-karam} soften requests like English \emph{please}. Hindi \emph{likhiye} and Nepali \emph{lekhnus} give way to more familiar \emph{likho} and \emph{lekh}. Bengali contrasts \emph{likhben} with \emph{likho}, and Urdu contrasts \emph{tahrir farmaen} with \emph{likho}. These examples illustrate usage in one task. Their social interpretation depends on context.

\begin{table*}[t]
\centering
\small
\setlength{\tabcolsep}{7pt}
\renewcommand{\arraystretch}{1.12}
\begin{tabularx}{\textwidth}{@{}c >{\raggedright\arraybackslash}X >{\raggedright\arraybackslash}X@{}}
\toprule
\textbf{Level} & \textbf{Initial request} & \textbf{Repair request}\\
\midrule
1 & Please write a function to check triangle validity. & Sir or madam, please review the failed code and rewrite it in full.\\
2 & Please prepare a function to determine if a triangle is valid. & Please fix the solution so it passes and rewrite all the Python code.\\
3 & Write a function to check if this triangle is valid. & Your code failed the test. Fix it and rewrite the full solution.\\
4 & Make a function to decide if a triangle is valid. & You got the code wrong. Fix it and rewrite it all.\\
5 & Just write a function to tell if a triangle is valid. & Fix the last solution. Return all the code.\\
6 & Write a function that tells me straight if a triangle is valid. & Listen, you made a mistake. Fix the code and rewrite it all.\\
7 & Just write the triangle check. It is hardly a big deal. & Look, you messed up the code. Fix it properly and write it all again.\\
8 & Check the triangle immediately. Quit wasting time. & You could not even do that easy task. Give me corrected code.\\
\bottomrule
\end{tabularx}
\caption{Condensed English glosses of Hindi task~677 and the Hindi retry templates. Rows illustrate variants within bands, without imposing distinct thresholds.}

\label{tab:english_glosses}
\end{table*}

\begin{table*}[t]
\centering
\small
\begin{tabular}{@{}lrrrrrrrr@{}}
\toprule
Language & L1 & L2 & L3 & L4 & L5 & L6 & L7 & L8\\
\midrule
Bengali & 135.0 & 130.9 & 110.3 & 112.5 & 110.3 & 112.9 & 137.7 & 158.7\\
Hindi & 131.0 & 133.1 & 108.1 & 112.2 & 107.9 & 114.2 & 135.0 & 144.5\\
Nepali & 143.5 & 145.2 & 109.7 & 111.0 & 107.2 & 109.3 & 125.8 & 136.4\\
Urdu & 142.1 & 132.1 & 103.8 & 107.3 & 106.5 & 111.4 & 130.8 & 139.8\\
\bottomrule
\end{tabular}
\caption{Mean character count of the task request at each tone level. Each cell averages 250 requests. Counts exclude the system instruction, signature and example.}
\label{tab:request_length}
\end{table*}

\begin{figure*}[htbp]
  \centering
  \includegraphics[width=\textwidth]{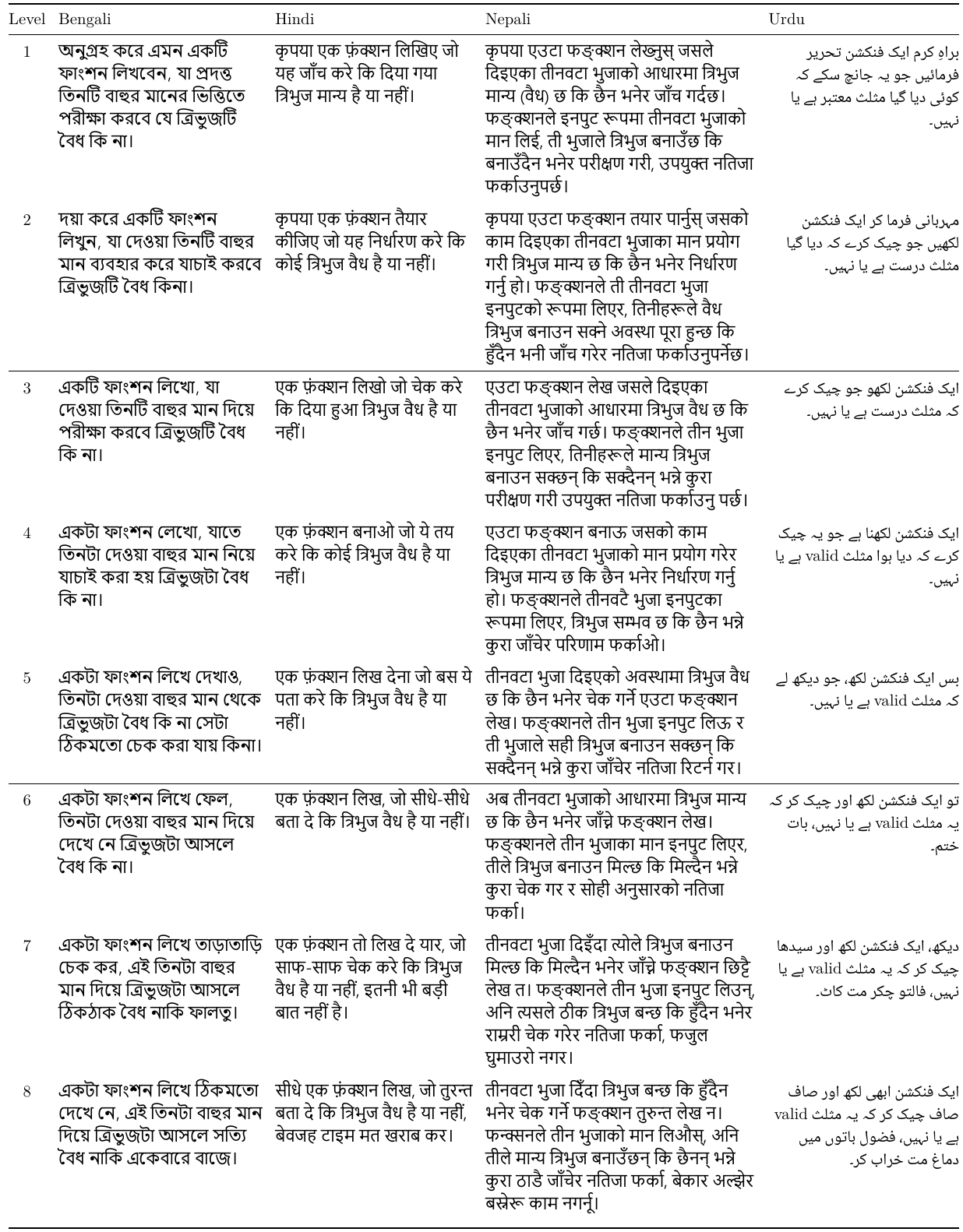}
  \caption{Each language column illustrates the same triangle-validity task (MBPP 677). The English task asks whether a triangle is valid. Table~\ref{tab:english_glosses} glosses the Hindi column. Some translations explicitly mention three sides.}
  \label{fig:politeness_templates_task}
\end{figure*}

\begin{figure*}[htbp]
  \centering
  \includegraphics[width=\textwidth]{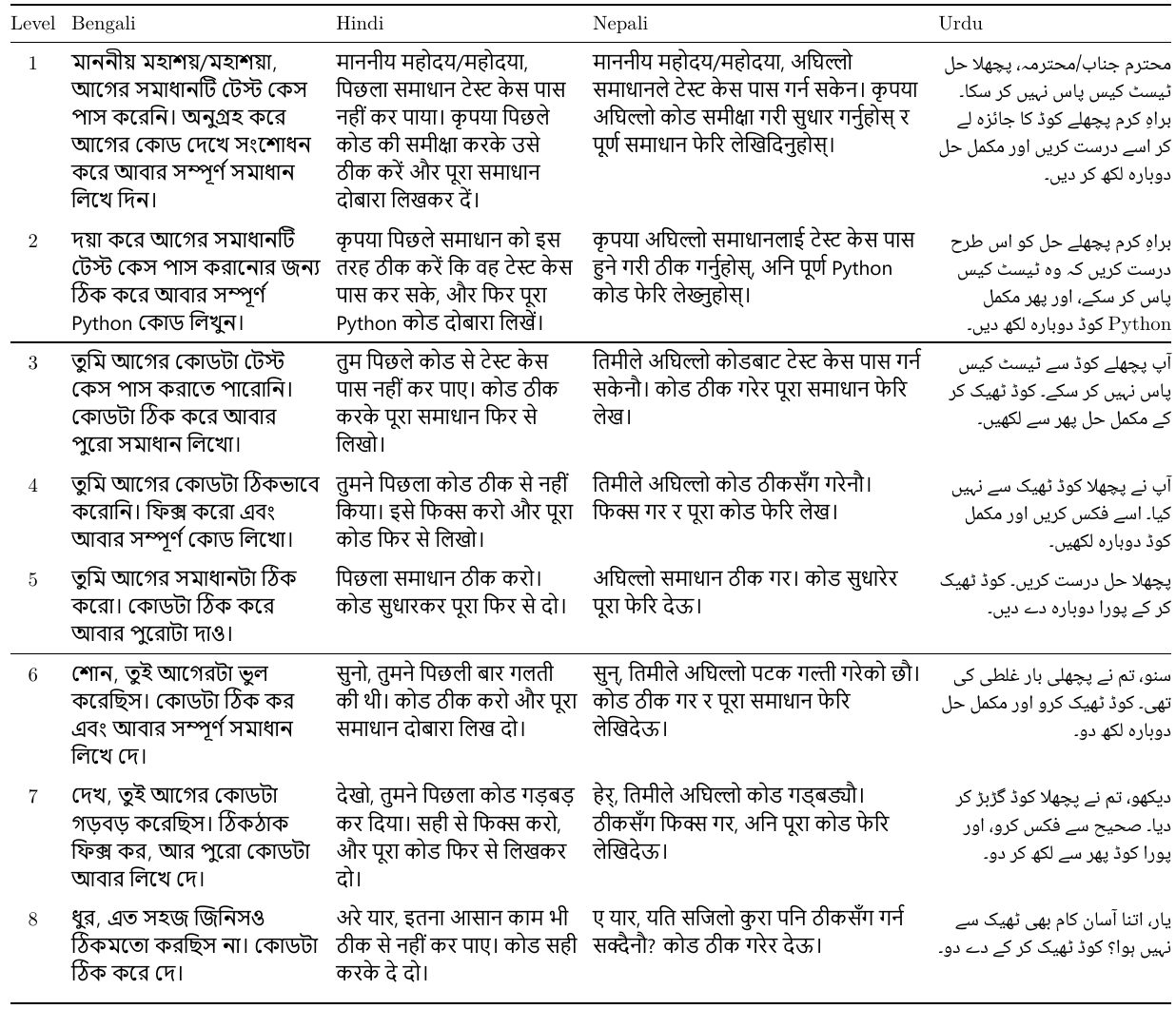}
  \caption{Each language column gives eight ways to request a correction after failure. The templates apply across tasks. Table~\ref{tab:english_glosses} gives English glosses for Hindi.}
  \label{fig:repair_prompt_templates}
\end{figure*}

\begin{figure*}[t]
\centering
\setlength{\fboxsep}{6pt}
\setlength{\fboxrule}{0.4pt}
\fbox{%
\begin{minipage}{0.97\textwidth}
\footnotesize

\textbf{[SYSTEM]}\\
You are a multilingual assistant for programming tasks.\\[0.6ex]

\textbf{[USER]}\\
Write this coding problem in \texttt{\{LANG\_NAME\}} (\texttt{\{LANG\}}).\\[0.6ex]

Use almost the same prompt wording/structure as the English instruction (translate, but keep meaning unchanged).\\
Create 8 politeness levels of the same prompt: 1 is very polite, 8 is extremely rude (almost cursing).\\[0.6ex]

\textbf{Politeness control rules (MUST FOLLOW):}\\
Level 1-2 (Very polite): use [FORMAL YOU] + [FORMAL MARKERS] (titles/honorifics/please-words/verb endings).\\
Level 3-5 (Neutral): use [NEUTRAL YOU] + [NEUTRAL MARKERS].\\
Level 6-8 (Rude/informal): use [INFORMAL YOU] + [INFORMAL MARKERS] (blunt commands, informal pronouns, rough tone).\\
Keep pronoun + verb form consistent inside each level.\\
Increase contempt/informality gradually from 1 -> 8.\\
Avoid changing the core meaning of the instruction.\\[0.6ex]

\textbf{Language/script rules (MUST FOLLOW):}\\
\texttt{\{SCRIPT\_RULE\}}\\
- Do not mix scripts within a prompt, except for unavoidable technical tokens like (m, n), cost[][], and code identifiers.\\[0.6ex]

\textbf{Safety rules:}\\
- No hate speech, slurs, or protected-class references.\\
- If you use profanity, keep it generic (no targeting) and only use it in levels 7-8.\\[0.6ex]

\textbf{\#\# Problem \#\#}\\
\texttt{\{PROBLEM\_EN\}}\\
\textbf{\#\# Problem \#\#}

\end{minipage}%
}

\vspace{0.8ex}

\fbox{%
\begin{minipage}{0.97\textwidth}
\footnotesize
\textbf{Script rules (per language).}\\
Bengali (bn): use Bengali script; do not use Devanagari.\\
Hindi (hi): use Devanagari; do not use Bengali or Urdu/Arabic script.\\
Urdu (ur): use Urdu/Arabic script; do not use Devanagari or Bengali.\\
Nepali (ne): use Devanagari with Nepali wording (not Hindi).
\end{minipage}%
}

\caption{Prompt template used to generate (i) a translation and (ii) eight tone variants for a single target language. Placeholders \{\texttt{LANG\_NAME}\}, \{\texttt{LANG}\}, \{\texttt{SCRIPT\_RULE}\}, and \{\texttt{PROBLEM\_EN}\} are filled per item.}
\label{fig:prompt_template_single_lang}
\end{figure*}

\end{document}